\documentclass[runningheads]{llncs}

\usepackage{lipsum}  
\usepackage{graphicx}
\usepackage{xcolor}
\usepackage{soul}
\sethlcolor{yellow}

\usepackage{amsmath,amssymb}
\usepackage{float}
\usepackage{needspace}
\usepackage{gensymb}
\usepackage{enumitem}
\usepackage[utf8]{inputenc}
\usepackage[parfill]{parskip}
\usepackage{lettrine}
\usepackage{amsthm}
\usepackage{multirow}
\usepackage{tabularx}
\usepackage{diagbox}
\usepackage[linesnumbered,ruled]{algorithm2e}
\usepackage{tikz}
\usepackage{babel}
\usepackage{float}
\usepackage{needspace}
\usepackage{gensymb}
\begin{document}
\emergencystretch 3em
\title{Near-field radiative heat transfer in plasmonic nanobubbles} 
\author{Sreyash Sarkar\inst{1} \and Jerome Sarr\inst{1} \and
Olivier Merchiers\inst{1} \and
Pierre-Olivier Chapuis\inst{1}}
\institute{Univ Lyon, CNRS, INSA Lyon, Université Claude Bernard Lyon 1, CETHIL UMR5008, F-69621, Villeurbanne, France\\
\email{sreyash.sarkar@insa-lyon.fr, olivier.chapuis@insa-lyon.fr}}
\maketitle

\section*{Abstract}
Illuminating metallic nanoparticles dispersed in liquids enables localized heating, generating nanobubbles around the particles, with applications in optical hyperthermia, microbiology, and solar-thermal devices. This process involves complex dynamics such as vaporization, molecular heat transfer, and multiple scattering of light. The radiative thermal interactions in plasmonic nanobubble configurations  must be characterized accurately, with an expected deviation from inaccurate predictions based on the Stefan-Boltzmann law because nanoparticles and the vapour shell are smaller than Wien’s wavelength. Small particles typically exhibit reduced effective emissivity, resulting in lower radiative fluxes while near-field photon tunneling can lead to a strong radiative heat exchange due to the proximity between the nanoparticle and the liquid. Using fluctuational electrodynamics and Mie theory in a concentric cavity, we compute the radiative heat transfer by either assimilating the nanoparticle to a dipole, involving both electric and magnetic contributions, or by including high-order multipolar terms for the nanoparticle in the spherical bubble cavity. During the incipient phase of bubble growth, nonlocal (spatial dispersion) effects must be accounted for in the thin vapour layer. We show that the radiative heat transfer is very strong during this phase, that the liquid region contributing to the radiative energy exchange becomes very thin, that gold-dipole--water-dipole interactions can dominate, that multiple reflections in the vapour cavity lead to interference features, and find that the temperature-dependent scaling can deviate strongly from the classical \(\dot{Q} \propto T^4\) power law. In particular, the regime of validity of the dipole approximation is limited in size when in a spherical cavity. These results close the energy balance of plasmonic nanobubbles and have implications for nanophotonic devices, thermal management, and biomedical applications.

\section{Introduction}
	
The study of nanoparticle-liquid systems has become a critical area of research, given their transformative potential in various fields such as optical hyperthermia, environmental remediation, and energy harvesting. At the heart of this research lies the ability of metallic nanoparticles to convert light into localized heat through plasmonic excitation, leading to phenomena such as nanobubble formation. Plasmonic nanobubbles form when metallic nanoparticles absorb light and transfer heat to the surrounding liquid medium, creating vapor-filled cavities. These bubbles expand rapidly in response to local heating and collapse explosively, which has garnered interest in biomedical applications such as targeted cancer therapies, where their localized, high-energy release can disrupt cellular structures. Plasmonic nanobubbles also hold significant promise in environmental applications, including water purification and solar-thermal energy conversion, positioning them as essential components in developing sustainable energy systems.
\\
The formation and dynamics of plasmonic nanobubbles are rooted in the interactions between nanoparticles and the surrounding liquid. When nanoparticles are illuminated by light, they absorb energy. Once heated, they dissipate heat by conduction to the environment and they also emit heat radiatively, which increases the temperature of the surrounding liquid. The localized heating leads to the formation of nanobubbles, which can grow and collapse based on the thermal energy balance of the system and the actual local fluid temperature. The first studies on nanoparticle heating dynamics established the foundational understanding of plasmonic nanobubbles, with Govorov and Richardson (2006) demonstrating that gold nanoparticles generate heat upon light absorption and transfer this heat to the liquid, promoting bubble formation \cite{govorov2006gold}. In subsequent years, further studies, such as those by Lapotko (2009), extended these findings, exploring the potential of plasmonic nanobubbles as optical agents for selective cell disruption in targeted therapies \cite{lapotko2009plasmonic}. Lukianova-Hleb et al. (2020) also demonstrated the utility of these nanobubbles in drug delivery systems, where their controlled collapse can enhance the penetration of therapeutic agents into tissues \cite{lukianova2020plasmonic}. Delcea et al. (2012) emphasized the importance of the nanoparticle-liquid interface in stabilizing nanobubbles, revealing the role of nanoparticle size, shape, and surface properties in bubble formation \cite{delcea2012evaluation}. In addition to their biomedical potential, plasmonic nanobubbles have found applications in renewable energy systems, particularly in solar-thermal energy conversion. Baffou and Quidant (2014) highlighted their ability to enhance water heating in solar-thermal systems, increasing energy conversion efficiency by concentrating heat at the nanoscale \cite{baffou2014applications}. Similarly, Govorov and Richardson (2006) explored their use in photonic energy conversion, where the heat generated by plasmonic nanoparticles is harnessed for energy harvesting purposes \cite{govorov2006gold}. 
To understand and optimize the performance of nanoparticle-liquid systems, advances in computational and theoretical models have become essential due to the complexity of the energy exchanges at stake. Vaporization of the liquid close to the nanoparticle surface has been addressed extensively in the last decade \cite{Merabia2014,Merabia2021,Merabia2024} and temperature distributions around nanoparticles could be predicted. In addition, many optical effects have been studied. For instance, studies comparing plasmonic systems with quantum dot materials and hybrid plasmonic configurations have contributed to a broader understanding of the thermal behaviors across various nanoparticle systems \cite{hu2019quantum}. Research into hybrid nanoparticle systems, which combine plasmonic nanoparticles with other materials such as quantum dots or carbon-based nano-materials, has also advanced significantly. These systems offer enhanced thermal properties and improved efficiency in energy conversion and heat management. Ashkin (1986) explored the use of optical trapping and manipulation of particles under thermal gradients, shedding light on the behavior of nanoparticles in response to light-induced forces \cite{ashkin1986optical}. Duhr et al. (2006) and Brown et al. (2010) studied thermal conductivity in nanoparticle suspensions, providing insights into the factors that govern the heat transfer and stability of these systems \cite{duhr2006molecules}. 
\\
Despite all these advancements, radiative heat transfer is still treated using strong unchecked approximations. Indeed, plasmonic nanobubbles are subject to near-field radiative interactions, where electromagnetic and thermal effects are involved, which requires studies beyond conventional thermal-radiation theory of opaque surfaces with the Planck/Stefan-Boltzmann laws. 
In order to describe accurately the radiative heat transfer, fluctuational electrodynamics \cite{rytov1987principles}, which combines electromagnetism and statistical physics related to thermal motion, 
needs to be applied to the nanoparticle-vapour-liquid systems, as it includes wave-mediated interactions and photon tunneling that are crucial for the understanding of the nanoscale thermal dynamics. The radiative transfer dynamics in nanoparticle-liquid systems has remained a challenging area of study due to the complex nature of interactions at the sub-wavelength scale. Traditional macroscopic models typically fail to capture the full extent of  small size radiative effects such as near-field radiative heat transfer (thermal-photon tunneling) and emission by objects of sub-wavelength size, which are essential for understanding heat transfer at the nanoscale. This study aims to address this gap by providing a detailed analysis of the radiative contributions within nanoparticle-liquid systems. Specifically, we focus on the size- and temperature-dependent variations in radiative heat transfer and explore the role of photon tunneling,  wave-mediated and nonlocal (spatial dispersion) interactions, which are fundamental to the success and efficient design of nanoparticle-based systems for a variety of applications.

\begin{figure}[h!]
    \centering
    \includegraphics[scale=0.6]{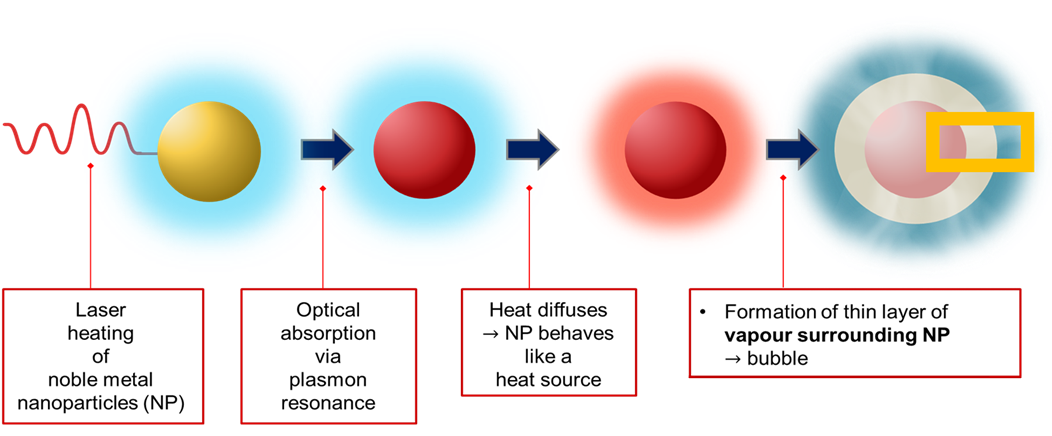}
    \caption{Process of growth of a plasmonic nanobubble as a result of external illumination. Radiative heat transfer takes place once the nanoparticle has heated up.}
    \label{fig:schematic}
\end{figure}

\section{Computation of radiative transfer for concentric spheres}
The heating effect in plasmonic nanoparticles arises from their capacity to absorb at specific optical wavelengths, which subsequently generates localized heating. This localized heat induces the formation of nanobubbles, with vaporization of the liquid occurring near the nanoparticle surface. The bubbles grow and collapse in response to local temperature gradients, significantly influencing the radiative transfer dynamics within the system. 
Fig. 1 summarizes the process of nanobubble generation and highlights the step where thermal radiation could impact the growth dynamics. In the following, we consider that the vapour is so diluted that it can be assimilated to vacuum. As a result, the studied configuration can be seen as a small sphere embedded in a concentric spherical medium of larger radius.


\subsection{Large gap and particle size approximations}
In macroscopic systems, the power exchanged between two concentric spheres is described by
\begin{equation}
\dot{Q} = S_1 . \frac{\sigma (T_1^4 - T_2^4)}{\frac{1}{\varepsilon_1} + \frac{1 - \varepsilon_2}{\varepsilon_2} \frac{S_1}{S_2} }
\end{equation}
where \( \sigma \) is the Stefan-Boltzmann constant, and \( T_1 \), \( \varepsilon_1 \), $S_1$,  \( T_2 \), \( \varepsilon_2 \) and $S_2$ are the temperatures, emissivities, and surface areas of the embedding and embedded spheres, respectively. Emissivity is a property of opaque surfaces, which requires the characteristic dimensions of the medium to exceed both the wavelength and the skin depth. If the embedded sphere is a nanoparticle acting as the heat source, its emissivity should be size-dependent at sub-wavelength scale, as discussed in \cite{Kattawar,Nguyen2018}. For particles smaller than the wavelength, one expects the dipole approximation to be valid.

Because the particle radius may be comparable to the electromagnetic skin depth over the contributing spectrum, a comprehensive expression for the electric and magnetic polarizabilities — valid for arbitrarily large skin depths — is necessary. Given that \( R_{NP} \ll \lambda \), where $\lambda$ is the wavelength, the electric and magnetic polarizabilities for nanoparticles, derived from Mie theory \cite{ChapuisAPL}, are expressed as
\begin{equation}
\alpha_E = 2\pi R_{\text{NP}}^3 \frac{\left[ 2 \left( \sin y - y \cos y \right) - x^2 \left( -\frac{\sin y}{y^2} + \frac{\cos y}{y} + \sin y \right) \right]}{\left[ \left( \sin y - y \cos y \right) + x^2 \left( -\frac{\sin y}{y^2} + \frac{\cos y}{y} + \sin y \right) \right]}
\end{equation}
\begin{equation}
\alpha_H = -2\pi R_{\text{NP}}^3 \left[ \left( 1 - \frac{x^2}{10} \right) + \left( -\frac{3}{y^2} + \frac{3}{y} \cot y \right) \left( 1 - \frac{x^2}{6} \right) \right]
\end{equation}
where \( \alpha_E \) and \( \alpha_H \) represent the electric and magnetic polarizabilities, respectively, with \( x=2\pi R_{NP} / \lambda \) as the size parameter in vacuum and \( y = \sqrt{\epsilon_{NP} (\omega)}. x \) the size parameter in the particle. When the skin depth is much larger than the particle radius, the electric polarizability reduces to the simple Clausius-Mossotti form:
\begin{equation}
\alpha_E = \frac{4\pi R^3_{\text{NP}} (\epsilon - 1)}{\epsilon + 2}
\end{equation}
\subsection{Dipole approach in the weak coupling regime}
We employ analytical models \cite{butler1964electromagnetic,asheichyk2018heat} to characterize thermal radiation in nanoparticle-vapour-liquid systems. We note that the bubble-dynamics timescale, \( \Delta t_{\text{bubble}} \), is much longer than that of the radiative processes, \( \Delta t_{\text{radiative}} \), so the exchange can be calculated for a fixed bubble radius under steady-state conditions. 
In general, the power exchanged between two objects at homogeneous temperatures (here the nanoparticle ($NP$) and the fluid $w$) separated by vacuum can be written as follows:
\begin{equation}
\dot{Q} = \int_0^\infty d\omega \, (\Theta(\omega,T_{\text{NP}})-\Theta(\omega,T_w))\tau_S(\omega)
\end{equation}
where $\Theta(\omega,T)=\frac{\hbar \omega}{e^{\frac{\hbar \omega}{k_B T}} - 1}$ is the mean energy of a Planck oscillator and $\tau_S$ a spectral transmission function. In Ref. \cite{butler1964electromagnetic}, the authors provide the electromagnetic fields within and outside a cavity for a noninteracting dipole located at the cavity centre. Neglecting multiple reflection between the cavity and the nanoparticle but considering multireflections of waves within the cavity, we are able to compute the radiative exchange between the nanoparticle assimilated to a dipole and the surrounding medium, i.e. the fluid, by computing the Poynting vector at the water surface and applying the fluctation-dissipation theorem for both the electric and magnetic dipoles:
\begin{equation}
\langle p_i(\mathbf{r}_1, \omega) p_j^*(\mathbf{r}_2, \omega') \rangle = \frac{4\pi \epsilon_0}{\omega} \, \Theta(\omega, T) \, \text{Im}(\alpha_E) \, \delta_{ij} \, \delta(\omega - \omega') \, \delta(\mathbf{r}_1 - \mathbf{r}_2),
\end{equation}
\begin{equation}
\langle m_i(\mathbf{r}_1, \omega) m_j^*(\mathbf{r}_2, \omega') \rangle = \frac{4\pi}{\omega \mu_0} \, \Theta(\omega, T) \, \text{Im}(\alpha_H) \, \delta_{ij} \, \delta(\omega - \omega') \, \delta(\mathbf{r}_1 - \mathbf{r}_2),
\end{equation}
where \( p_i \) and \( m_i \) are the components of the electric and magnetic dipole moments along direction \( i \). The delta functions \( \delta(\omega - \omega') \) and \( \delta(\mathbf{r}_1 - \mathbf{r}_2) \) reflect the absence of correlation in fluctuations at different frequencies and spatial locations. This approach may be regarded as a weak-coupling approximation between the nanoparticle and the fluid \cite{Sarr2016}. Interestingly, this approach allows computing the absorption as a function of the depth in water, as the Poynting vector can be computed at an arbitrary position. However, the dipole approximation is expected to hold only under the condition that \( R_{\text{cavity}} >~ 3R_{NP} \).

\subsubsection{Mie theory for concentric spheres}
\mbox{} \\
Another more complete approach uses a scattering matrix formalism describing rigorously the full electromagnitc problem of the concentric spheres \cite{asheichyk2018heat}. 
Unfortunately, this approach does not provide directly the absorption profile as a function of depth in the water. 
The scattering matrix elements of the sphere, denoted by \( \mathcal{T}_l^P \), which encapsulate the scattering properties of a sphere of order \( l \) and polarization \( P \), are employed in order to calculate the power emitted by the nanoparticle. Similarly, the scattering matrix elements for the cavity are represented by \( \mathcal{T}_l^{\tilde{P}} \). 
The solution is evaluated using recursive relations for spherical Bessel functions. The use of upward and downward recursion schemes improves the numerical evaluation \cite{asheichyk2018heat}. 
The resulting formulation for the power emitted by the sphere can be expressed as follows:
\begin{equation}
\dot{Q} = -\frac{2\pi}{\hbar^2} \int_0^\infty d\omega \, \Theta(\omega, T_\text{NP}) \sum_{P = M, N} \sum_{l=1}^\infty (2l + 1) \frac{\left(\text{Re} \, \tilde{\mathcal{T}}_l^{P}+1\right)\left(\mathcal{T}_l^P + \lvert \mathcal{T}_l^P \rvert^2 \right)}{\lvert 1 - \mathcal{T}_l^P \tilde{\mathcal{T}}_l^{P} \rvert^2}
\end{equation}
The net power is the difference between this expression and the same at the water temperature. One can observe that the denominator resembles the typical Fabry-Perot term. In the following, we will systematically compare the dipole and rigorous approaches.

\section{Deviations from macroscopic theory in the dipole approximation}
\subsection{Magnetic and electric contributions}

\begin{figure}[h!]
    \centering
    \includegraphics[scale=0.7]{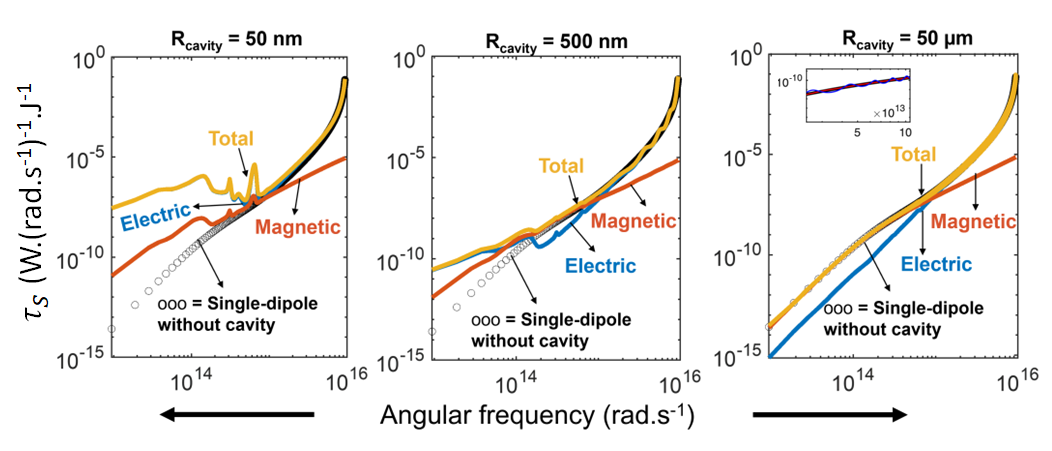}
    \caption{Spectral transmission functions $\tau_S$ for different cavity sizes and a nanoparticle radius of 20 nm. Insert in (c): zoom on the magnetic contribution at low frequency comparing the weak coupling approximation and the dipole solution based on Eq. (5).}
    \label{fig:Fig2}
\end{figure}

Most of the results are provided for water at ambient temperature and for a nanoparticle heated up to a few hundred kelvins above ambient. Fig. 2 shows the contributions of both the electric and magnetic dipoles to the transmission function (spectral power normalized by the mean energy of the Planck oscillator) for a nanoparticle temperature of 500 K and different cavity sizes. The analysis reveals that, for large cavities, the magnetic dipole dominates in the low-frequency regime while the electric dipole is prominent at higher frequencies. Notably, the total dipole emission for the large cavity closely matches that of a single electromagnetic dipole without a cavity, illustrating that a small particle in a large bubble behaves equivalently to a particle surrounded by equilibrium conditions. 
Multireflections are prominent for \(R_{\text{cavity}} > 50~\mu\)m (as shown in the zoomed view), with an increase in the period and amplitude of oscillations at larger values of \(R_{\text{cavity}}\) and in calculations at $R_{\text{cavity}} = 500$ nm. 
For small cavities, near-field enters into play and the electric-dipole contribution dominates. This is also highlighted in Fig. 3, where the typical transition size is observed to be slightly below 1 µm. Interestingly, the radiative heat exchange in the near field exhibits spectral resonances associated with the permittivity of water, in contrast to large cavity sizes, where it is very regular, as shown in Fig. \ref{fig:Fig2}.

\begin{figure}[h!]
    \centering
    \includegraphics[scale=0.65]{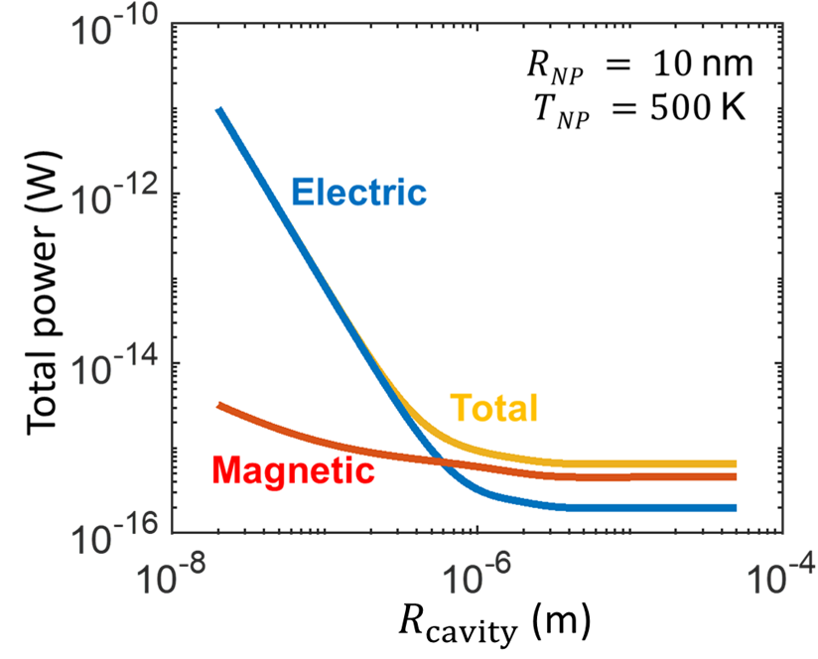}
    \caption{Radiative heat transfer between the nanoparticle and water as a function of bubble radius}
    \label{fig:Fig3}
\end{figure}


\subsection{Small-size and near-field effects vs macroscopic formulae}
\begin{figure}[h!]
    \centering
    \includegraphics[scale=0.55]{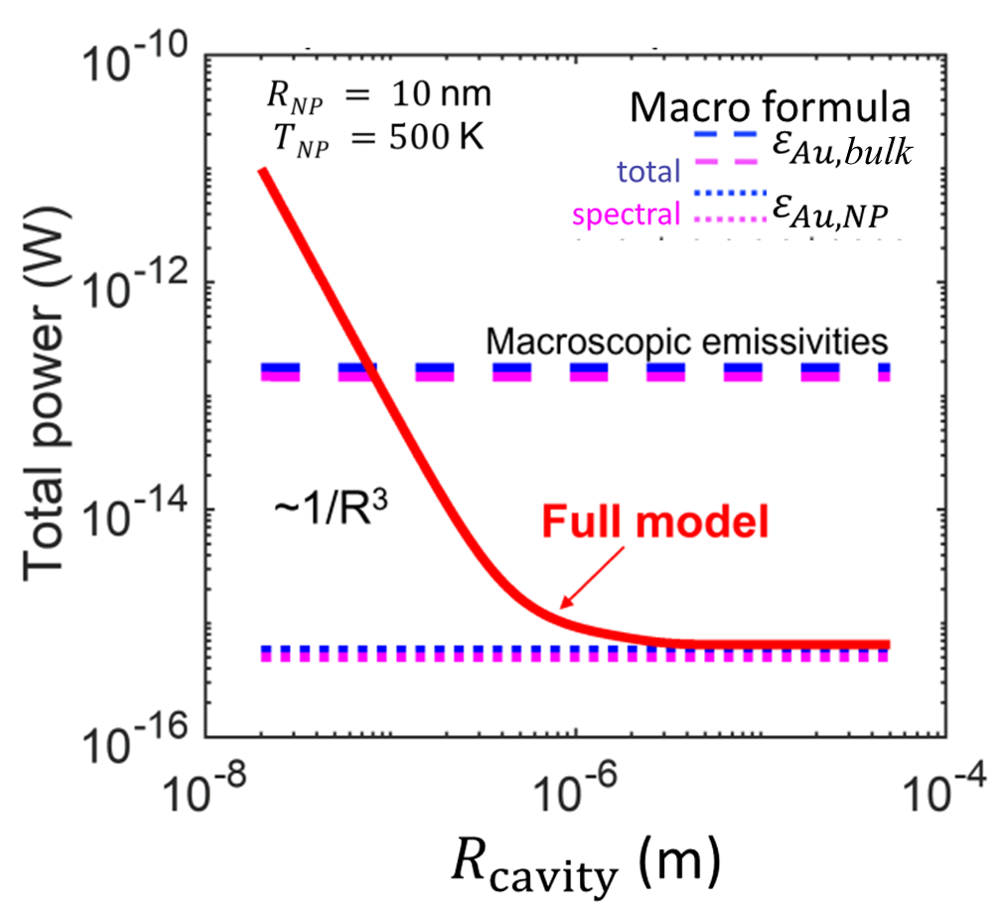}
    \caption{Comparison of models for estimating the particle-bubble radiative heat transfer as a function of bubble size:  weak-coupling model (red), macroscopic formulae involving total emissivity (Stefan-Boltzmann) or spectral one (Planck, resp. dashed blue and purple), macroscopic formulae involving effective emissivity of a nanoparticle in the total (dotted blue, Stefan-Boltzmann) and spectral (dotted purple, Planck) expressions.}
    \label{fig:Fig4}
\end{figure}

To further contextualize these results, we compare the calculated dipolar radiative power with macroscopic predictions based on the Stefan-Boltzmann law (Figure \ref{fig:Fig4}). The comparison reveals that usual macroscopic models, which rely on hemispherical emissivity relations without size corrections, deviate significantly from the calculated power. However, when microscopic emissivity relations are applied, the computed power aligns closely with the predictions of our model in the far field. In the near field, the radiative power can exceed the macroscopic predictions, emphasizing the importance of size corrections and the need for the appropriate computation in all cases.

\begin{figure}[h!]
    \centering
    \includegraphics[scale=0.7]{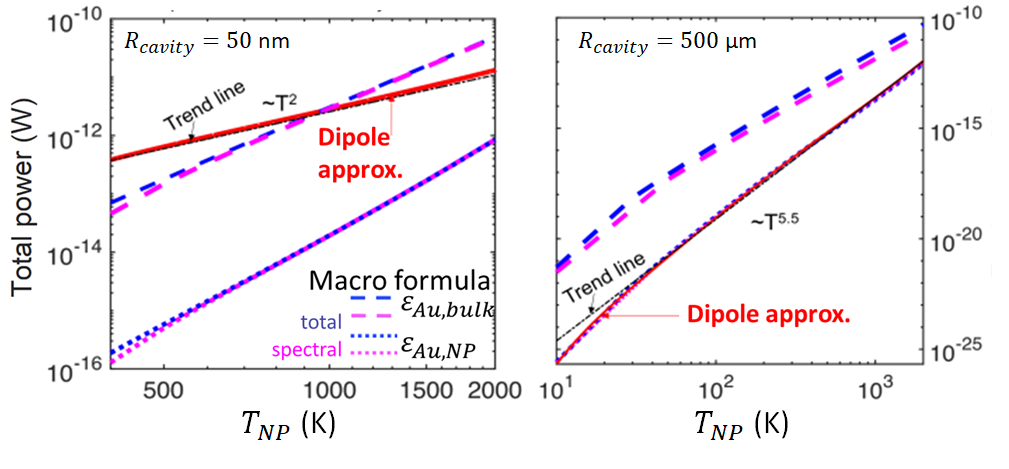}
    \caption{Total calculated dipolar radiative power at an NP radius of 10 nm and a temperature of 500 K compared with powers calculated by the Stefan-Boltzmann law of macroscopic thermal radiation. Large dashed lines correspond to equations employing hemispherical emissivity relations without including size correction, whereas small dashed lines represent emissivity relations for micro/nanoscopic objects.}
    \label{fig:Fig5}
\end{figure}

Figure 5 shows the temperature dependence of the electromagnetic dipole contribution. The deviation from the classical Stefan--Boltzmann prediction, which follows the scaling \(\dot{Q} \propto T^4\), becomes evident for all cavities. Only powers calculated with microscopic emissivity relations match the calculated power from the model in the far field, which can surpass microscopic predictions in the near field. Above 300 K, radiative heat transfer scales differently for small and large cavities, following \(\dot{Q} \propto T_{\text{NP}}^2 \) for small cavities and \(\dot{Q} \propto T_{\text{NP}}^{5.5}\) for large cavities. This material-dependent scaling law, which diverges from the classical Stefan-Boltzmann prediction, is particularly pronounced at elevated temperatures, further underscoring the importance of nanoparticle size and cavity interactions in the thermal behavior of the system. 

\subsection{Water layer contributing to the radiative exchange}
\begin{figure}[h!]
    \centering
    \includegraphics[scale=0.8]{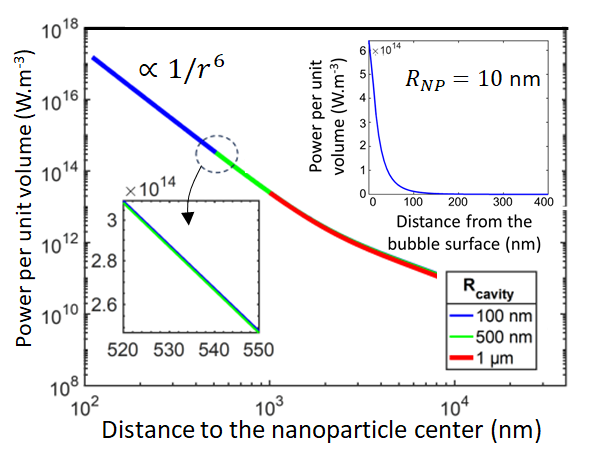}
    \caption{Local power per unit volume exchanged by the nanoparticle and the fluid as a function of the distance to the cavity center, for various cavity sizes. Insert: Power per unit volume absorbed as a function of distance to the cavity surface, in linear scale.}
    \label{fig:Fig6}
\end{figure}

The skin depth of water in the infrared takes values within the micrometer-millimetre range, with large values close to the visible, where water is almost transparent. For large bubbles, absorption in water leads therefore to a moderate power per unit volume close to the bubble surface. However, near-field exchange takes place due to dipole-dipole coupling, which leads to large fluxes and decays severely as a function of distance. One can therefore expect the absorbed power per unit volume to be very significant for small cavity sizes, over thin layers. In Fig. 6, we plot the absorption profile in the fluid as a function of distance to the nanoparticle centre for three different cavity sizes by assimilating the nanoparticle to a dipole. It is seen that there is a strong distance dependence due to the $1/d^6$ distance dependence of dipole-dipole coupling. In this double logarithmic scale, the profile appears to be approximately independent of the bubble radius. In order to determine the contributing layer to the exchange, we plot in the insert the power per unit volume as a function of distance to the bubble surface. For a nanoparticle with a radius of 10 nm and a bubble of $100$-nm radius, most of the heat is absorbed over the first $50$ nm, highlighting the high flux density close to the bubble surface, in contrast to the far-field case.

\subsection{Limitations of the dipole approximation}
\begin{figure}[h!]
    \centering
    \includegraphics[scale=0.8]{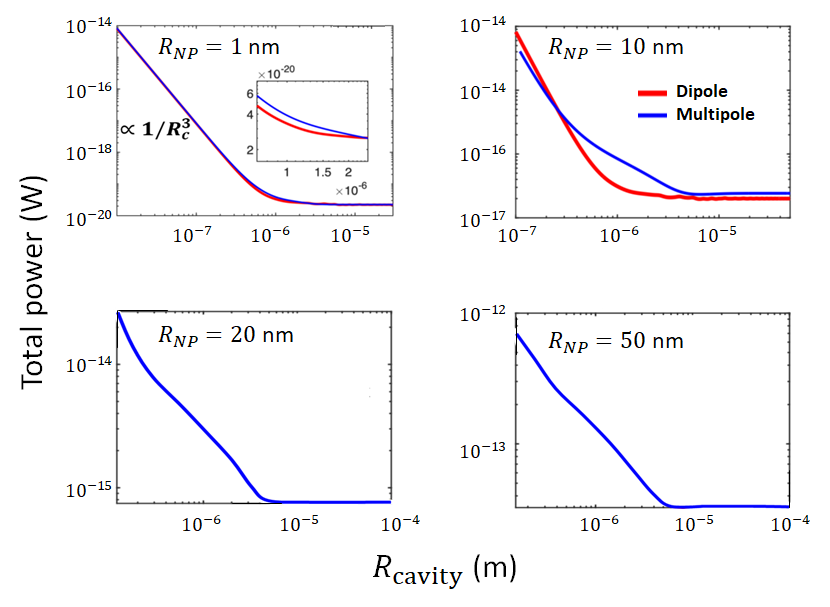}
    \caption{Total power exchanged by the nanoparticle and the fluid as a function of the cavity radius, for different nanoparticle radii. Red: dipole approximation; blue: full Mie calculation.}
    \label{fig:Fig7}
\end{figure}

We now compare the dipole approximation and the full calculation in Fig. 7. It can be seen that for very small radii ($R_{NP}=1$ nm) the dipole contribution is sufficient to compute the power accurately if one considers only far and near fields - there is already a small deviation in the transition regime as highlighted in the insert, {which may result from neglecting cross-coupling terms here (see Manjavacas et al. \cite{Manjavacas2012}). Higher-order multipoles are already required for a radius $R_{\text{NP}}=10$ nm in all regimes. At larger nanoparticle sizes, the deviation from the inverse-cube dependence on cavity radius in the near field takes place over a wider range of cavity radii. A general conclusion is that it seems that the dipole approximation is difficult to apply for the case of concentrating spheres, where the density of energy is very large at the cavity centre. This calls for future investigations in the case of off-centered nanoparticles, as results could be significantly different.

\section{Incipient instants of the bubble growth and nonlocal radiative heat transfer}
\subsection{Nonlocal approach}

The incipient instants of bubble growth occur when the distance between the nanoparticle and the cavity is very small. While the Mie-theory approach of \cite{asheichyk2018heat} is in principle able to deal with arbitrary sizes for both nanoparticle and cavity, an issue is the well-documented divergence of the radiative exchange for small distances between surfaces \cite{Chapuis2008}, due to the use of local (spatially nondispersive) permittivities. Implementing nonlocal (i.e. spatially dispersive) permittivities $\epsilon(\omega, k)$ within this framework may be possible, but here we rely on a simpler approach, where the surfaces between the particle and the water are assumed to be so close that they can be considered locally flat with respect to the distance between them. As a consequence, one can first compute the radiative exchange between flat surfaces and then extrapolate to the spherical geometry. This is possible only if the penetration depth in the metal is smaller than the nanoparticle radius. It is to be noted here that the skin depth is $\approx 30$ nm in the infrared in far field for metals, but the penetration depth is smaller in near field as it is typically close to the inter-bodies distance, see Ref. \cite{Basu2009}. The nonlocal dielectric function of gold is well known and should be computed according to the Lindhard-Mermin formulae for full accuracy. Here we rely on the approximate hydrodynamic expressions \cite{Halevi}, which allow to remove the divergence of flux at small distances. Note that we correct the Drude damping term $\Gamma$ according to Kreibig \cite{Kreibig1969} to include the finite-size effect of the gold nanoparticle: $\Gamma = \Gamma_0 + v_F/R_{\text{NP}}$. In the current work, we do not consider the temperature dependence of the plasma frequency $\omega_p$ and of the Drude losses $\Gamma_0$, but this extension is straightforward. Finally:
\begin{equation}
\varepsilon(\omega,k)=\varepsilon_\infty-\frac{\omega_p^2}{\omega(\omega+i\Gamma)-\beta^2 k^2}
\end{equation}
where $\varepsilon_\infty$ is the interband response, $\beta^2=\frac{3}{5}v_F^2$ and $v_F$ is the Fermi velocity. Here, we do not separate longitudinal and transverse permittivities, and implement this permittivity directly in the Polder-van Hove expression of the radiative heat flux $q$ between two semi-infinite media \cite{Polder}:
\begin{equation}
\begin{array}{l}
q=\int_0^\infty [\Theta(\omega,T_1)-\Theta(\omega, T_2)] d\omega \\ \times \Sigma_{j=\mathrm{TE,TM}}  [\int_0^{\omega/c} Tr_{j,prop}(\omega,k_{\rho}) \frac{k_\rho dk_\rho}{(2\pi)^2}
+\int_{\omega/c}^{\infty} Tr_{j,evan}(\omega,k_{\rho}) \frac{k_\rho dk_\rho}{(2\pi)^2}],
\end{array}
\end{equation}
where the sum is over the polarizations, $k_{\rho}$ is the parallel wavevector, and the transmission coefficients read:
\begin{equation}
\begin{array}{l}
Tr_{j,prop}=\frac{(1-|r_{j,01}|^2) (1-|r_{j,02}|^2)}{| 1-r_{j,01}r_{j,02}e^{-2i k_{z0} d}|^2},\\
Tr_{j,evan}=4\frac{Im(r_{j,01}) Im(r_{j,02})}{| 1-r_{j,01}r_{j,02}e^{-2 Im(k_{z0}) d}| ^2},
\end{array}
\end{equation}
with the $r_{j,0m}(\omega, k_\rho)$ being the Fresnel reflection coefficients at interfaces between vacuum 0 and media of interest $m = $\{water, gold\}, and $d$ the distance between the surfaces of the gold nanoparticle and water. $k_{z0}=\sqrt((\omega/c)^2-k_\rho^2)$ is the perpendicular contribution to the wavevector. Evanescent contributions, i.e. photon tunneling contributions, are those responsible for $k_\rho>\omega/c$.

\subsection{Nonlocal permittivity of water}

Determining the permittivity of water accurately in confined geometries is a current topic of interest (Refs. \cite{Kavokine2022,Netz2024,Berthoumieux,Dufils2024,Berthoumieux2}). Note that it depends strongly on temperature above room temperature (see Ref. \cite{DAGASTINE2000351}), and that we assume in the following that water stays at ambient temperature. Here, we implement the dielectric function according to the model developed by Kavokine et al. \cite{Kavokine2022}, where a molecular-dynamics approach was used and fitted with an analytical model of the so-called surface response function $g_w(q, \omega)$. The local-approximation $g_w(0, \omega)$ asymptotically approaches a value governed by the bulk dielectric permittivity of water ($\varepsilon_w(\omega)$):
\begin{equation}
    g_w(0, \omega) = \frac{\varepsilon_w(\omega) - 1}{\varepsilon_w(\omega) + 1},
    \label{eq:gw_q0}
\end{equation}
which is the well-known high-wavevector asymptotics of the imaginary part of the Fresnel reflection coefficient of the material (here water)-vacuum interface. Kavokine et al. have suggested that the surface response function can be parametrized as a sum of two Debye relaxation terms, characterized by resonance frequencies $\omega_{D,1} = 1.5$ meV and $\omega_{D,2} = 20$ meV. The functional form reads:
\begin{equation}
    g_w(q, \omega) = \frac{e^{(-q/q_0)}}{1 - i\omega/\omega_{D,1}} + \frac{2-e^{(-q/q_0)}}{1 - i\omega/\omega_{D,2}} . \frac{1}{2}\exp [a+a'(1+(\frac{q}{b})^\alpha)^{1/\alpha}].
    \label{eq:gw_fit}
\end{equation}
It can be seen in the insert of Fig. 8 how the resonances of water permittivity are contributing to the radiative exchange at the very first instants. Integrated over frequency and parallel wavevector, the radiative flux is computed for a nanoparticle of radius equal to 20 nm in Fig. 8. While the local assumption leads to a diverging flux, the nonlocal approach allows to level off the values for small distances. It can be seen that the nonlocal flux substantially exceeds the blackbody reference value. The strongest nonlocal effect is that in the gold nanoparticle, but both nonlocalities should be accounted for. Note that the smallest separation considered here is not intended to represent a physically realizable gap, but illustrates the saturation produced by the nonlocal response at the shortest distances.



\begin{figure}[h!]
    \centering
    \includegraphics[scale=0.6]{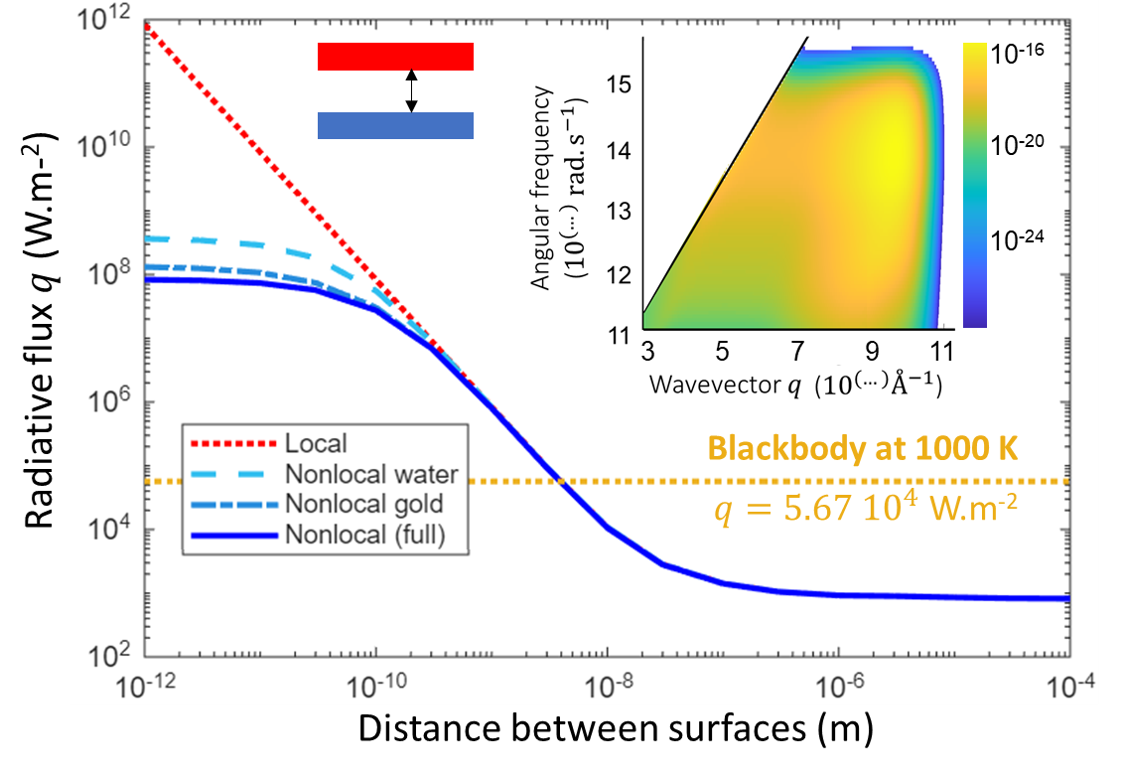}
    \caption{Radiative heat flux between a hydrodynamic-nonlocal gold surface with modified Drude damping losses at 1000 K and nonlocal water at room temperature as a function of distance, and comparison with different degrees of nonlocality. The blackbody flux is also represented. Insert: contribution $\Theta(\omega,T_1) k_\rho Tr_{TM,evan}$ to the radiative heat flux as a function of frequency and parallel wavevector for initial distances.}
    \label{fig:Fig8}
\end{figure}

\subsection{Power vs particle-bubble distance}
By integrating the flux over the surface of the nanoparticle $\dot{Q}=q.4\pi R_{\text{NP}}^2$, we are able to obtain the power exchanged by the nanoparticle and water for any bubble size from the incipient instants to arbitrary-large bubble sizes. The intersection between $\dot{Q}$ computed so and that computed with Mie theory provides us with this master curve, as shown in Fig. 9. It is seen that the power can substantially exceed the value estimated from the Stefan--Boltzmann law and its distance dependence strongly differs (it increases when distance decreases, while the opposite is predicted in the macroscopic approach). The Figure also confirms that the prediction from the semi-infinite media is possible only when the bubble and nanoparticle radii are close. Finally, at large distance, as highlighted above, the sub-wavelength effect dominates and the power is lower than that predicted by Stefan-Boltzmann's law with macroscopic emissivities.

\begin{figure}[h!]
    \centering
    \includegraphics[scale=0.5]{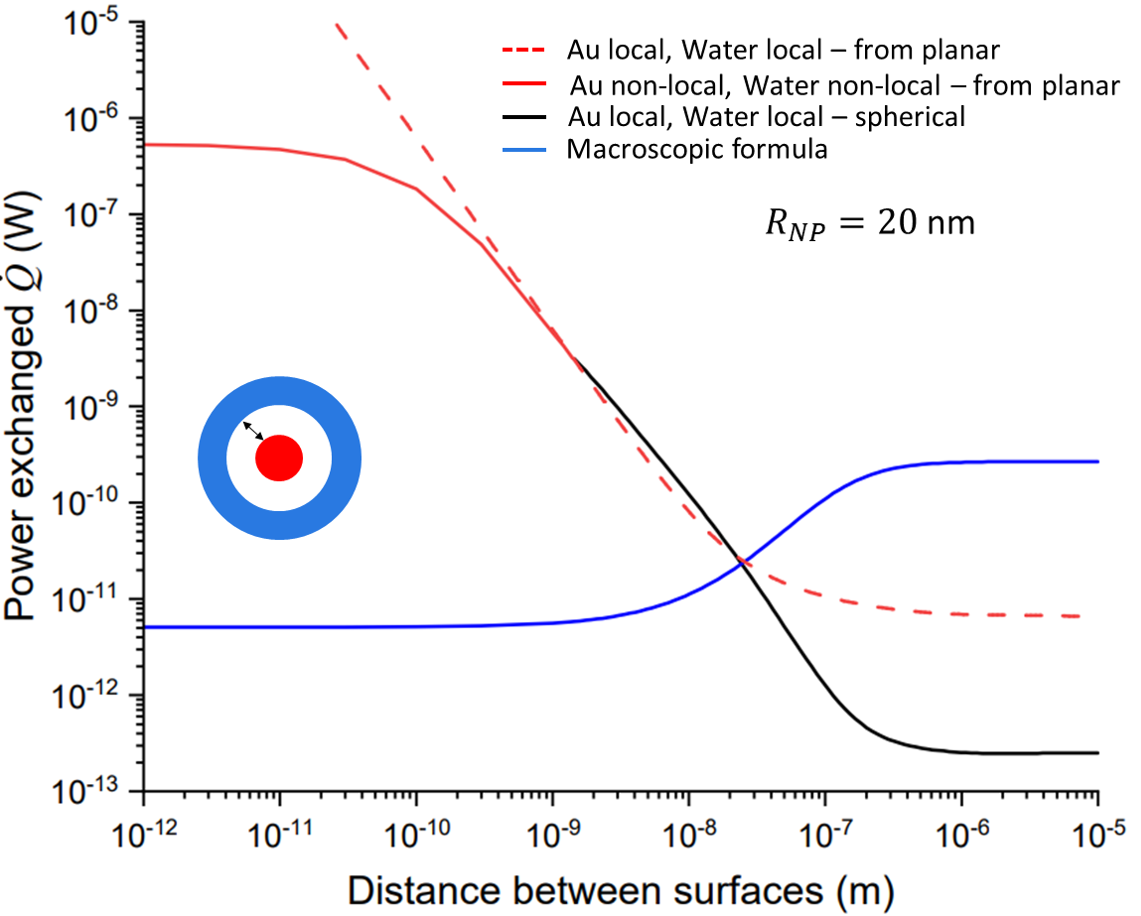}
    \caption{Exchanged power between a gold nanoparticle and the water bubble, obtained by reconciling the nonlocal (short distances) and local (larger distances) power curves. The macroscopic prediction and the extrapolation from the planar configuration are shown for comparison.}
  \label{fig:Fig9}
\end{figure}
\section{Conclusions}
This study provides a comprehensive understanding of the radiative and thermal properties of nanoparticle-bubble systems, emphasizing the intricate interplay between the electric and magnetic dipole as well as multipolar contributions. While the influence of the bubble (cavity) diminishes as its size increases, the transition from electric-dipole dominance in the near field to magnetic-dipole dominance in the far field illustrates the complexity of radiative transfer in confined nanoscale systems. Traditional macroscopic models, such as the Stefan-Boltzmann law, fail to capture these size-dependent corrections, particularly in near field. The comparison of radiative power with macroscopic emissivity relations reveals significant deviations, especially at elevated temperatures, where the radiative transfer scales differently depending on bubble (cavity) size. For a small size, the radiative power scales as \(\dot{Q} \propto T_{\text{NP}}^2\), while for a larger one, it follows \(Q \propto T_{\text{NP}}^{5.5}\). Note that such temperature dependence is not universal in nanoscale systems. Finally, we have suggested an approach to address also the first instants of the bubble growth by including nonlocal permittivities of gold and water, which demonstrates that the initial radiative heat flux is larger than the blackbody one by orders of magnitude. 

Building on these insights, several future directions emerge. Expanding this work to multi-particle systems and non-spherical geometries would shed light on cooperative thermal effects and interparticle interactions. 
We assume that including the permittivity of dilute molecules in the vapour would not change much these results, but one could test with effective medium theory according to the molecule density. 
Additionally, exploring a broader range of materials, including hybrid and anisotropic nanoparticles, under diverse thermal and optical conditions, could generalize the observed behaviors. 
This radiative heat exchange mechanism will be added in full numerical codes \cite{Merabia2014,Merabia2021,Merabia2024} including all transfer phenomena, addressing dynamical behaviours such as collapsing bubbles or pulsed heat sources, to examine transient thermal effects and time-dependent radiative transfer. The use of these findings in practical applications, such as high-efficiency thermal management in nanophotonic devices, targeted heat delivery in biomedical therapies, and optimization of renewable energy systems, could significantly impact technological advancements. 

\section*{Acknowledgements}
We acknowledge the support of project ANR-21-CE30-0027. We thank S. Merabia for pointing to this topic, and M. Orrit for discussion.
\newpage
\newpage
\bibliographystyle{unsrt}
\bibliography{refs}
\end{document}